\documentclass[11pt,a4paper]{article}
\usepackage{notes}
\definecolor{indigo}{rgb}{0.0, 0.25, 0.75}
\newcommand{\cllbar}{\bar{\mathcal{C}}_{LL}}
\newcommand{\E}{\epsilon}

\newcommand{\sij}[2]{s_{{#1} {#2}}}

\newcommand{\nn}{\nonumber \\}
\newcommand{\mubar}{\bar{\mu}}

\newcommand{\mzsq}{m_Z^2}
\newcommand{\tbf}[1]{{\bf T}^{#1}}
\newcommand{\za}[2]{{\langle {#1} {#2} \rangle}}
\newcommand{\zb}[2]{{\left[ {#1} {#2} \right]}}
\newcommand{\zaw}[2]{{\langle {#1} {#2} \rangle}_{\!\omega}}
\newcommand{\zbw}[2]{{\left[ {#1} {#2} \right]}_{\omega}}

\newcommand{\zabw}[3]{{\left.\langle {#1} | {#2} | {#3} \right]}_{\omega}}

\newcommand{\cll}[2]{\mathcal{C}^{#1}_{LL#2}}

\newcommand{\amp}[2]{\mathcal{A}^{#1}_{#2}}

\newcommand{\aq}{{\bar{q}}}

\newcommand{\txb}[1]{\textcolor{indigo}{#1}}
\newcommand{\fac}{G_{\{L,R\}}}
\newcommand{\angspinor}[1]{|#1\rangle}
\newcommand{\sqspinor}[1]{|#1]}

\newcommand{\AtsqNLP}[2]{	[\mathcal{\tilde{A}}^2]^{#1}_{#2}|_{\text{NLP}}}
\newcommand{\AsqNLP}[2]{	\left[\mathcal{A}^{#1}_{#2}\right]^2_{\text{NLP}}}
\newcommand{\slog}{\log\left( \frac{s_{45}}{\mubar^2}\right )}
\newcommand{\alog}{\log\left( \frac{s_{12}s_{45}}{s_{13}s_{23}}\right )}
\newcommand{\sqamp}[2]{\left|\mathcal{A}^{#1}_{#2}\right|^2}

\newcommand{\bjet}{$\mathcal{B}\!+\!jet$~}
\newcommand{\ajet}{$\gamma+jet$~}
\newcommand{\wjet}{$W\!+\!jet$~}
\newcommand{\hjet}{$H\!+\!jet$~}
\newcommand{\zjet}{$Z+jet$~}

\newcommand{\dsigma}[2]{\left.	s_{12}^2\frac{d^2\sigma^{#1}_{#2}}{ds_{13}\,ds_{23}}\right|_{\text{NLP-LL}}}

\graphicspath{{images/}}

\title{Angular structures and jet associated Z boson production beyond leading power}
\addauthor{a}{Sourav Pal}
\addauthor{b,c}{Shuvendu Roy}
\addauthor{d}{Satyajit Seth}

\addaffiliation{a}{PRISMA Cluster of Excellence, Institut für Physik, Staudinger Weg 7, \\ \,
Johannes Gutenberg-Universität Mainz, D  55099 Mainz, Germany}
\addaffiliation{b}{Theoretical Physics Division, Physical Research Laboratory, \\ \,
Navrangpura, Ahmedabad 380009, India}
\addaffiliation{c}{Discipline of Physics, Indian Institute of Technology, Palaj, \\ \,
Gandhinagar 382424, Gujarat, India}
\addaffiliation{d}{The Institute of Mathematical Sciences, Taramani, Chennai 600113, India}
\addemail{palsoura@uni-mainz.de}
\addemail{shuvendu@prl.res.in}
\addemail{seth@imsc.res.in}
\reporttype{Preprint}
\version{MITP-26-072}
\abstracttext{%
We investigate the next-to-leading-power (NLP) effects on the radiation function arising from 
the emission of both soft gluons and soft quarks in the next-to-eikonal limit, using the framework of colour ordered helicity amplitudes. 
To further elucidate the structure of the radiation pattern, we examine the drag effect and demonstrate that the angular asymmetry induced by QCD 
coherence persists even in the presence of next-to-soft corrections. Finally, we investigate the role of NLP radiation in 
\zjet production at the LHC, providing further evidence for the universal features of jet-associated vector boson production.
}
\begin{document}
\maketitle
\section{Introduction}
The study of soft radiation in gauge theories has a long history spanning more than six decades. The first systematic understanding of next-to-soft effects emerged from the analysis of soft-photon emission in Low's theorem~\cite{Low:1958sn}, which was subsequently generalized in refs.~\cite{Burnett:1967km,DelDuca:1990gz}. The universal structure of soft radiation has since revealed remarkable all-order properties of gauge theories. Over the past decade, the study of next-to-soft radiation has gained renewed momentum, motivated both by theoretical developments and by the increasing demand for precision predictions at the Large Hadron Collider. In particular, the lack of definitive signals of physics beyond the Standard Model has shifted attention toward precision measurements, where subleading soft effects can play an important role. Consequently, substantial effort has been devoted to understanding and incorporating next-to-soft effects using a variety of approaches at different perturbative orders, resulting in an extensive body of literature~\cite{
Laenen:2010uz,Laenen:2008gt,Bonocore:2020xuj,Gervais:2017yxv,Gervais:2017zky,Laenen:2020nrt,DelDuca:2017twk,vanBeekveld:2019prq,Bonocore:2014wua,Bahjat-Abbas:2018hpv,Ebert:2018lzn,Kolodrubetz:2016uim,Moult:2016fqy,Chang:2017atu,Moult:2019uhz,Czakon:2023tld,Agarwal:2025dvo,Agarwal:2025owu}.

The most simple and elegant way to study the next-to-soft effects is to use the soft theorem for gauge and gravity theories~\cite{Strominger:2013jfa,Luo:2014wea,Casali:2014xpa}, which establishes a relation between the $(n+1)$-particle helicity amplitude and the corresponding $n$-particle non-radiative amplitude at both leading power (LP) and next-to-leading power (NLP) as following,
\begin{align}
	\mathcal{A}_{\,n+1}^{\text{LP+NLP}}\bigg(\left\{ \lambda\angspinor s,\sqspinor s\right\} ,\left\{ \angspinor 1,\sqspinor 1\right\} ,\ldots,\left\{ \angspinor n,\sqspinor n\right\} \bigg) & \,=\,\frac{1}{\lambda^{2}}\frac{\braket{1n}}{\braket{1s}\braket{ns}}\times\mathcal{A}_{\,n}\bigg(\left\{ \angspinor 1,\sqspinor{1^{\prime}}\right\} ,\ldots,\left\{ \angspinor n,\sqspinor{n^{\prime}}\right\} \bigg)\,, \label{eq:LPplusNLP}
\end{align}
where the soft particle carries `$+$' helicity, and we have used the holomorphic soft limit $\ket{s} \rightarrow \lambda \ket{s}$, and $|s]\rightarrow |s]$. The overall prefactor multiplying the Born amplitude, upon extracting the $\lambda^{-2}$ scaling, corresponds to the eikonal factor. The shifted spinors take the form as given below,
\begin{align}
|1]^\prime\,=\, |1] + \Delta_s^{(1,n)}|s]\,, \qquad
|n]^\prime\,=\, |n] + \Delta_s^{(n,1)}|s]\,,
\end{align}
where $\Delta_s^{(i,j)}=\lambda \frac{\za{j}{s}}{\za{j}{i}}$ encodes the NLP contribution of the colour ordered amplitude. The corresponding expressions for the emission of a `$-$' helicity gluon are obtained straightforwardly by interchanging the angle and square spinors.

The next correction that one needs to take into account at NLP is the radiation of soft quarks in the next-to-eikonal limit, 
which in the helicity basis is obtained by using soft quark operators defined in~\cite{Pal:2024eyr}, and are given by,
\begin{align}
	\mathcal{Q}^{q_{s}^{+}\bar{q}_{h}^{-}\to g_{c}^{-}}\,=  \,  -\frac{1}{\braket{sh}}\,, \qquad  
\mathcal{Q}^{g_{h}^{+} q_{s}^{+}\to q_{c}^{+}}\,=  \, -\frac{1}{\braket{sh}}\,,
\label{eq:sqop}
\end{align}
where the superscript on the left hand side indicates the nature of radiation of the soft quark, and the helicities.

The study of the NLP radiation function is of considerable interest from both theoretical and phenomenological perspectives. From the theoretical viewpoint, it offers insight into the structure of next-to-soft radiation, whose properties remain comparatively less explored. On the phenomenological front, understanding its behaviour is an important step towards the development of parton shower algorithms that systematically incorporate NLP corrections while preserving the coherence properties of QCD radiation. In this article, we investigate the NLP radiation function within the framework of colour ordered helicity amplitudes and the soft theorem. We further analyse the drag effect in the NLP radiation pattern, which plays an essential role in maintaining QCD coherence in the presence of next-to-soft emissions. To illustrate these aspects, we consider $Z$-boson production as a representative colour-singlet process for the study of the NLP radiation function, and \zjet as an example for investigating the drag effect. We emphasise, however, that the underlying formalism and the physical conclusions are not specific to these processes but are applicable to a broader class of processes.

As is well known, the inclusion of corrections up to NLP gives rise to two distinct sets of logarithms in the cross section, which can be traced to LP and NLP contributions to the amplitude. 
It was shown in~\cite{DelDuca:2017twk} that the cross section for production of colour-singlet particle at the LHC is universal based on a formula based on shifting a pair of momenta in the leading order non-radiative amplitude square. Further, recently in~\cite{Pal:2025ffp}, we investigated single boson plus jet production and argued that the universality extends for next-to-soft gluon and quark radiation at NLP for jet associated production, and confirmed its validity for Higgs and $W$ boson plus jet production in~\cite{Pal:2023vec,Pal:2024eyr,Pal:2025mgo}. In the final part of this work, we derive the NLP leading-logarithmic contributions to $Z$-boson production in association with a jet. We establish that the universal structure of the NLP leading logarithms persists also in the presence of neutral current interactions. This analysis thereby completes the NLP leading logarithmic description of \bjet production at the LHC, with $\mathcal{B}$ collectively denoting the scalar and electroweak gauge bosons in the Standard Model, and provides a further step towards achieving precision in collider predictions beyond leading power.

The remainder of this article is organised as follows. Section~\ref{sec:radi} is devoted to the study of the radiation function in terms of spinor variables at both LP and NLP, arising from soft gluon and/or soft quark emissions in the eikonal and/or next-to-eikonal limit. In section~\ref{sec:drag}, we investigate the drag effect associated with next-to-soft gluon emissions and its role in preserving QCD coherence. Section~\ref{sec:zjet} presents our results for the NLP leading logarithmic (NLP-LL) contributions to \zjet production at the LHC. Finally, we conclude in section~\ref{sec:conclu} with a summary of our main findings.
\section{Radiation function}
\label{sec:radi}
Angular ordering is a manifestation of colour coherence in QCD, governing the angular distribution of successive soft gluon emissions. Extending this description beyond the leading soft approximation is of particular theoretical interest. In this regard, next-to-soft gluon corrections to the angular ordering variable have been investigated using a shifted-momentum prescription applied at the level of the squared matrix elements~\cite{vanBeekveld:2023gio}. In this work, we revisit this question at the amplitude level, starting directly from colour ordered helicity amplitudes. In particular, we introduce a modified eikonal factor that incorporates next-to-eikonal contributions and demonstrate that it correctly captures the associated effects on the angular ordering variable. Our results are consistent with the existing analysis up to an overall factor, which can be traced to the angular dependence arising from the squared Born amplitude, included as a multiplicative factor in the corresponding expression of ref.~\cite{vanBeekveld:2023gio}. Furthermore, we extend our investigation to soft-quark emission and analyse the corresponding radiation function, thereby providing a broader account of the angular structure of soft radiation beyond the leading approximation. This amplitude-level formulation offers an independent and unified framework for examining the contributions of soft gluon and soft quark emissions to the radiation pattern.

\subsection{Angular ordering}
The differential cross section for the (n+1)-particle final state, that includes the emission of one soft gluon, can be expressed as,
\begin{align}
d\sigma_{n+1}\,=\, d\sigma_n \frac{dE_s}{E_s} \frac{d\Omega}{2\pi} \frac{\alpha_s}{2\pi} \sum_{ij}C_{ij}W_{ij} \,,
\label{eq:defnx}
\end{align}
where $E_s$ is the energy of the emitted soft gluon and $d\Omega$ denotes the corresponding element of solid angle. The factor $C_{ij}$ denotes the colour factor associated with the pair of coloured particles $i$ and $j$, 
with the sum extending over all relevant dipoles. The term $W_{ij}$ denotes the corresponding radiation function, which at LP takes the following form,
\begin{align}
W_{ij}\,&=\ \frac{2 E_s^2\, \sij{i}{j}}{\sij{i}{s}\,\sij{j}{s}}\,,
\label{eq:dipdef}
\end{align}
where $\sij{k}{\ell}=2(p_k.p_\ell)$ for massless particles $k$ and $\ell$. 
As can be seen from eq.~\eqref{eq:LPplusNLP}, $W_{ij}$ is obtained from the square of the eikonal factor multiplied by twice the square of the soft-gluon energy. This factor compensates for the energy dimension of the squared eikonal contribution, rendering the radiation function dimensionless. Consequently, $W_{ij}$ encodes the angular dependence of soft-gluon emission from the dipole formed by particles $i$ and $j$.

It is useful to decompose the radiation function into two contributions, each associated with one of the hard particles, 
\begin{align}
W_{ij}\,=W^{[i]}_{ij}+W^{[j]}_{ij}\,,
\label{eq:wijsplit}
\end{align}
where 
\begin{align}
W^{[i]}_{ij}\,&=\,\frac{1}{2} W_{ij} + \left(\frac{E_i E_s}{s_{is}} - \frac{E_j E_s}{s_{js}}\right) \,, \nn
W^{[j]}_{ij}\,& =\,\frac{1}{2} W_{ij} + \left(\frac{E_j E_s}{s_{js}}-\frac{E_i E_s}{s_{is}} \right)\,.
\label{eq:defWij}
\end{align}
This decomposition isolates the leading collinear singularities associated with the respective hard particles, thereby disentangling the overlapping singular contributions. Moreover, it exhibits a characteristic angular-ordering property, which can be made manifest by adopting a suitable parametrisation of the momenta. Without loss of generality, we choose the three-momentum of particle $i$ along the $z$-axis and that of particle $j$ in the ($x,z$)-plane. The momenta are then parametrised as, 
\begin{align}
\hat{p}_i\,&=(1,0,0,1)\,,\nn
\hat{p}_j\,&=(1,\sin \theta_{ij},0,\cos \theta_{ij})\,,\nn
\hat{p}_s\,&=(1,\sin \theta_{is}\cos \phi_{is},\sin\theta_{is}\sin \phi_{is},\cos{\theta_{is}})\,,
\label{eq:angpara}
\end{align}
where $\theta_{ij}$ denotes the angle between the two hard particles, while $\theta_{is}$ and $\phi_{is}$ specify the polar and azimuthal angles of the soft emission.

The angular ordering structure becomes apparent upon integrating the modified radiation function over the azimuthal angle of the soft emission. In particular, for the contribution associated with particle $i$, one obtains 
\begin{align}
\overline{W}^{[i]}_{ij}\,=
\frac{1}{2 \pi} \int d\phi_{is}\,W^{[i]}_{ij}\,=\, \frac{1}{2(1-\cos\theta_{is})}\left( 1+ \frac{\cos\theta_{is}-\cos\theta_{ij}}{\left|\cos\theta_{is}-\cos\theta_{ij}\right|} \right)\,.
\label{eq:lpang}
\end{align}
It follows that $\overline{W}^{[i]}{ij}$ is non-vanishing only for $\cos\theta_{is}>\cos\theta_{ij}$, or equivalently, for $\theta_{is}<\theta_{ij}$. 
Thus, the azimuthally integrated radiation associated with particle $i$ has support only within a cone of half-opening angle $\theta_{ij}$ around its direction and vanishes outside this angular region. 
An analogous result holds for the contribution associated with particle $j$. This establishes the angular ordering property of the decomposed radiation functions, whereby each contribution is restricted to 
the angular region bounded by the opening angle of the hard dipole. Angular ordering constitutes a fundamental feature of QCD parton-shower algorithms, where it plays a central role in the organisation and generation of successive emissions. An analogous phenomenon occurs in photon emission and is known as the Chudakov effect.

\subsection{Angular ordered eikonal factor}
In this subsection, we demonstrate that angular-ordering effects can be implemented directly at the amplitude level. For illustrative purposes, we consider the process $q (p_1) \bar{q} (p_2)\to Z (p_3)$, although the formalism developed below 
is readily generalised to arbitrary colour-singlet production processes. As is evident from eq.~\eqref{eq:LPplusNLP}, the emission of a `$+$' helicity gluon, with momentum $p_4$, from the Born amplitude gives rise to the following eikonal factor,
\begin{align}
\mathcal{E}_{12}=\frac{\za{1}{2}}{\za{1}{4} \za{2}{4}}\,.
\label{eq:eik}
\end{align}
To make the angular ordering information explicit, we disentangle the contributions associated with emissions from the quark and anti-quark legs. In particular, for emission from the quark leg, we define the following modified 
angular ordered eikonal factor,
\begin{align}
\hat{\mathcal{E}}_{14,2} = \hat{\mathcal{E}}_{14,2}^{(s)} + \hat{\mathcal{E}}_{14,2}^{(c)}\,,
\label{eq:eiknew}
\end{align}
which incorporates the angular-ordering constraint at the amplitude level, where
\begin{align}
\hat{\mathcal{E}}_{14,2}^{(s)} = \frac{\zaw{1}{2}}{\zaw{1}{4} \zaw{4}{2}}\,,
\label{eq:eiknews}
\end{align}
\begin{align}
\hat{\mathcal{E}}_{14,2}^{(c)} = \frac{1}{2} \frac{1}{\zbw{1}{2}}\left(\frac{\zbw{1}{4}}{\zaw{2}{4}}-\frac{\zbw{2}{4}}{\zaw{1}{4}}\right)\,.
\label{eq:eiknewc}
\end{align}
The subscript $\omega$ in the spinor notation indicates that the energy dependence has been factored out of the corresponding spinor products, leaving only their angular dependence. The rescaled spinor products are defined as,
\begin{align}
\zaw{i}{j}=\frac{\za{i}{j}}{\sqrt{E_i E_j}}\,, \qquad \zbw{i}{j}=\frac{\zb{i}{j}}{\sqrt{E_i E_j}}\,,
\label{eq:rescaled}
\end{align}
and this convention is particularly useful for isolating the angular structure of the eikonal factor, which governs angular ordering. We note that eq.~\eqref{eq:eiknew} consists of the standard eikonal factor supplemented by two additional terms, which serve to isolate the overlapping singularities. These terms, given in eq.~\eqref{eq:eiknewc}, are constructed so as to satisfy the required little group scaling properties and mass dimension constraints. Furthermore, 
\begin{align}
\frac{1}{2}\left(\hat{\mathcal{E}}_{24,1} - \hat{\mathcal{E}}_{14,2}\right) = \frac{\zaw{1}{2}}{\zaw{1}{4} \zaw{2}{4}}\,,
\label{eq:recovered}
\end{align}
recovers precisely the angular-dependent part of eq.~\eqref{eq:eik} and the relative minus sign in this combination originates from the fact that quarks and antiquarks transform in the fundamental and anti-fundamental representations of $SU(3)$, respectively. The quadratic contributions involving $\hat{\mathcal{E}}_{is,j}^{(c)}$ can be omitted from the outset, as they do not introduce any independent angular singularity structures and vanish upon summation, {\em i.e.}, 
\begin{align}
\hat{\mathcal{E}}_{14,2}^{(c)} \, \hat{\mathcal{E}}_{14,2}^{\ast(c)} + 
\hat{\mathcal{E}}_{24,1}^{(c)} \, \hat{\mathcal{E}}_{24,1}^{\ast(c)} -
\hat{\mathcal{E}}_{14,2}^{(c)} \, \hat{\mathcal{E}}_{24,1}^{\ast(c)} -
\hat{\mathcal{E}}_{24,1}^{(c)} \, \hat{\mathcal{E}}_{14,2}^{\ast(c)} = 0\,,
\label{eq:eiknewc2}
\end{align}
where $\mathcal{E}^\ast$ denotes the complex conjugate of $\mathcal{E}$, obtained by interchanging the angle and square spinor brackets. 

Imposing the above condition, any $\hat{\mathcal{E}}^{(c)} \hat{\mathcal{E}}^{\ast(c)}$ contribution can be consistently discarded ab initio. Consequently, upon squaring eq.~\eqref{eq:eiknew} we obtain,
\begin{align}
\left|\hat{\mathcal{E}}_{14,2}\right|^2 &= \hat{\mathcal{E}}_{14,2}^{(s)} \, \hat{\mathcal{E}}_{14,2}^{\ast(s)} + 
\hat{\mathcal{E}}_{14,2}^{(s)} \, \hat{\mathcal{E}}_{14,2}^{\ast(c)} +
\hat{\mathcal{E}}_{14,2}^{(c)} \, \hat{\mathcal{E}}_{14,2}^{\ast(s)} \nn
&= \frac{\zabw{1}{2}{1}}{\zabw{1}{4}{1} \zabw{2}{4}{2}} + \frac{1}{\zabw{1}{4}{1}} - \frac{1}{\zabw{2}{4}{2}}\,,
\label{eq:eiknewsc}
\end{align}
which gives precisely $W^{[1]}_{12}$ and proceeding analogously, one obtains the corresponding contribution $W^{[2]}_{12}$, in complete agreement 
with the result presented in eq.~\eqref{eq:defWij}. Expanding the shorthand notation $\zabw{i}{j}{k}=\zaw{i}{j} \zbw{j}{k}$ and adopting the parametrisation defined in eq.~\eqref{eq:angpara}, the integration of $\left|\hat{\mathcal{E}}_{14,2}\right|^2$ over the azimuthal angle $\phi_{14}$ yields the expected angular ordering prescription shown in eq.~\eqref{eq:lpang}. This establishes that the present formalism, despite being formulated at the amplitude level, consistently implements the desired angular ordering feature. The corresponding expressions for the `$-$' helicity gluon emission follow analogously upon exchanging the angle and square spinors, as dictated by parity conjugation.

\subsection{Impact at next-to-leading power}
\begin{figure}[t]
\begin{center}
\includegraphics[scale=0.5]{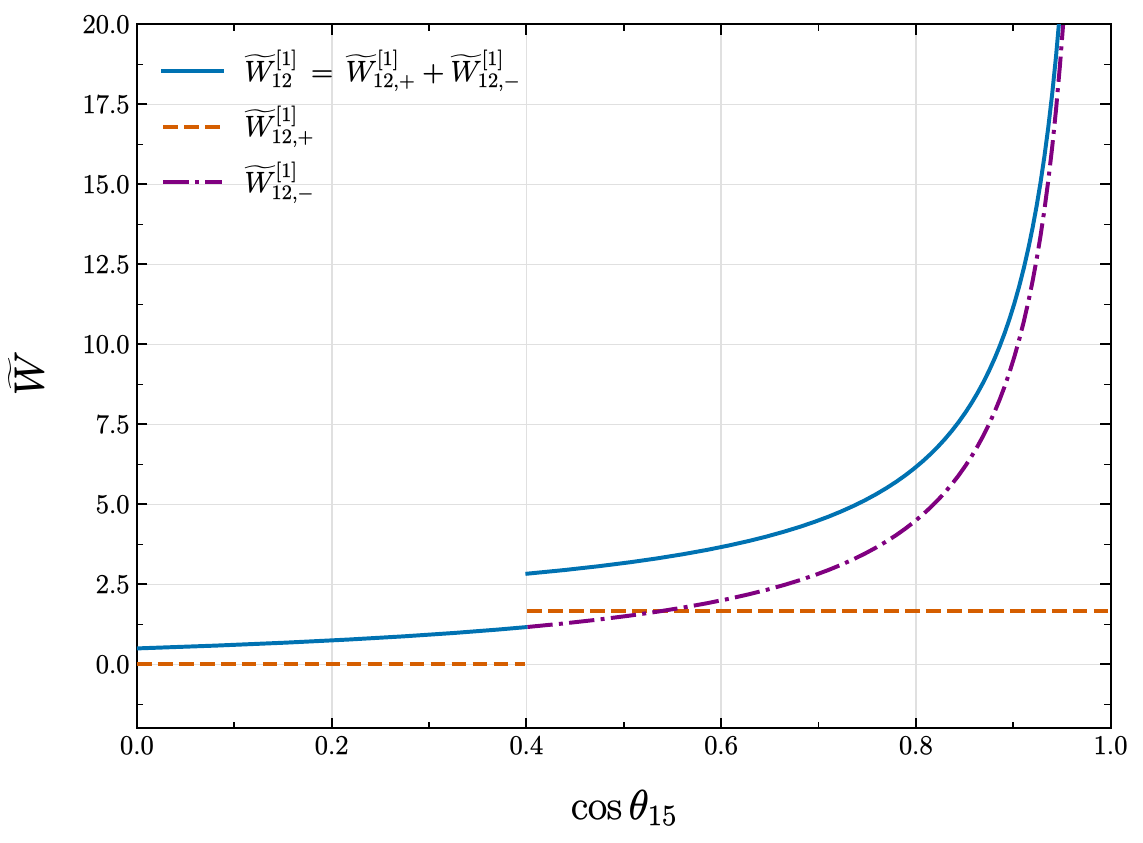}
\caption{Plot of $\widetilde{W}^{[1]}_{12}$ as a function of $\cos\theta_{15}$ for next-to-soft gluon radiation, along with its individual helicity dependent contributions $\widetilde{W}^{[1]}_{12,+}$ and $\widetilde{W}^{[1]}_{12,-}$, for $\cos\theta_{12}=0.4$. The solid blue curve corresponds to the result summed over gluon helicities, while the dotted orange and purple curves represent the contributions from positive and negative helicity gluon radiation, respectively.}
\label{fig:gangplot}
\end{center}
\end{figure}

At NLP, next-to-soft gluon emission becomes sensitive to the spin of the hard particles. The resulting contributions can therefore be obtained by implementing appropriate shifts of the spinors, as discussed in the introduction around eq.~\eqref{eq:LPplusNLP}. For the process $q\aq\to Z$, with a gluon emitted from either the quark or anti-quark in the next-to-soft limit, the Born-weighted NLP squared amplitudes give rise to the following angular contributions respectively for `$+$' and `$-$' helicity gluon emissions, 
\begin{align}
\widetilde{\mathcal{A}}^2_{+}=\frac{\zabw{1}{4}{1}}{\zabw{1}{2}{1}}\,, \qquad
\widetilde{\mathcal{A}}^2_{-}=\frac{\zabw{2}{4}{2}}{\zabw{1}{2}{1}}\,.
\end{align}
Throughout this article, the sum over the three physical polarisation states of the $Z$ boson is understood, unless stated otherwise. We now proceed to evaluate, 
\begin{align}
\widetilde{W}^{[1]}_{12,h} = \tilde{\mathcal{A}}^2_{h}   \left|\hat{\mathcal{E}}_{14,2}\right|^2\,,
\end{align}
which serves as the NLP analogue of $W^{[1]}_{12}$ for a next-to-soft gluon of helicity $h=\pm$. Employing the parametrisation introduced in eq.~\eqref{eq:angpara} and integrating over the azimuthal angle $\phi_{14}$ we obtain,
\begin{align}
\frac{1}{2 \pi} \int d\phi_{14}\,\widetilde{W}^{[1]}_{12,+}\,&=\,\frac{1}{2(1-\cos\theta_{12})}\left( 1+ \frac{\cos\theta_{14}-\cos\theta_{12}}{\left|\cos\theta_{14}-\cos\theta_{12}\right|} \right)\,,\\
\frac{1}{2 \pi} \int d\phi_{14}\,\widetilde{W}^{[1]}_{12,-}\,&=\,\frac{1}{2} \cot^2\left(\frac{\theta_{14}}{2}\right)\,.
\end{align}
Interestingly, angular ordering is preserved for the emission of a `$+$' helicity gluon, whereas it is violated for `$-$' helicity gluon emission in the next-to-soft limit. Upon summing the two expressions above, we recover the corresponding result of ref.~\cite{vanBeekveld:2023gio}, up to an overall factor of $(1-\cos\theta_{12})$, which accounts for the angular dependence of the squared Born amplitude, owing to the use of Born-weighted NLP squared amplitudes. 
In Figure~\ref{fig:gangplot}, we display the $\cos\theta_{15}$ dependence of the quantity $\widetilde{W}^{[1]}_{12}=\widetilde{W}^{[1]}_{12,+}+\widetilde{W}^{[1]}_{12,-}$, together with its individual components $\widetilde{W}^{[1]}_{12,+}$ and $\widetilde{W}^{[1]}_{12,-}$, for a fixed value of $\theta_{12}$ corresponding to $\cos\theta_{12}=0.4$. The behaviour of $\widetilde{W}^{[1]}_{12}$ closely follows that of $\widetilde{W}^{[1]}_{12,-}$, indicating that the latter provides the dominant contribution to the sum. In particular, $\widetilde{W}^{[1]}_{12,-}$ exceeds $\widetilde{W}^{[1]}_{12,+}$ throughout the considered range $0<\cos\theta_{15}<1$, except in the narrow interval $0.4<\cos\theta_{15}<0.538$, where $\widetilde{W}^{[1]}_{12,+}$ is larger.

Furthermore, the contribution responsible for the violation of angular ordering becomes increasingly dominant as $\theta_{14}$ decreases, corresponding to the collinear limit in which the emitted gluon becomes aligned with the quark direction. This behaviour can be understood from the helicity-dependent splitting functions.
In particular, in the soft-collinear limit $z\to1$, the splitting function $P_{q^+\!\to q^+ g^+}$ does not contain a contribution at $\mathcal{O}((1-z)^0)$, whereas such a contribution is present in $P_{q^+\!\to q^+ g^-}$. The latter therefore gives rise to a non-vanishing next-to-soft contribution in the collinear limit. This is consistent with the sensitivity of NLP radiation to hard-collinear dynamics and provides a natural explanation for the helicity dependence of the angular ordering behaviour observed above.

We now turn to the analysis of the angular dependence in the soft-quark limit, since soft-quark emission also contributes to the NLP corrections. The corresponding discussion for soft anti-quark emission proceeds analogously. As a representative example, we consider the off-diagonal partonic channel $q^+(p_1)\, g^-(p_2) \to Z(p_3)\, q^+(p_4)$, taking the outgoing quark with momentum $p_4$ to be soft; denoting it by $q_s$ hereafter, in order to distinguish it from that of the incoming quark. Following the discussion in ref.~\cite{Pal:2024eyr}, it is straightforward to see that only a single quark operator $\mathcal{Q}^{g_2^- \aq_s^- \to \aq_2^-}$ contributes in this channel, since 
$Z$ boson production through a purely gluon-initiated channel is forbidden at tree level. The angular dependence of the Born-weighted squared matrix element is therefore entirely captured by the following factor, 
\begin{align}
W_q=\frac{1}{\zabw{2}{4}{2}}\,.
\end{align}
We parametrise the momenta of the particles involved in this process as given below, 
\begin{align}
\hat{p}_2\,&=(1,0,0,1)\,,\nn
\hat{p}_1\,&=(1,\sin \theta_{12},0,\cos \theta_{12})\,,\nn
\hat{p}_4\,&=(1,\sin \theta_{24}\cos \phi_{24},\sin\theta_{24}\sin\phi_{24},\cos{\theta_{24}})\,,
\label{eq:angpara}
\end{align}
and upon performing the integration over the azimuthal angular variable $\phi_{24}$ we obtain, 
\begin{align}
\frac{1}{2 \pi} \int d\phi_{24}\,W_q\,&=\,\frac{1}{4} {\rm cosec}^2\left(\frac{\theta_{24}}{2}\right)\,,
\end{align}
which again indicates to the absence of angular ordering pattern in the soft quark emission contribution. Both soft quark and next-to-soft gluon emissions thus lead to a breakdown of angular ordering at NLP, in marked contrast to the angular ordering behaviour observed at LP.

\section{Drag Effect}
\label{sec:drag}
The drag effect provides a particularly elegant manifestation of colour coherence in QCD. It refers to the enhanced probability of soft gluon radiation in the angular regions between the quark--gluon and anti-quark--gluon jets, accompanied by a depletion of radiation in the region between the quark--anti-quark jets. In this section, we investigate this phenomenon in the context of the $q\aq\to Zg$ process and examine how the emission of an additional (next-to-)soft gluon is influenced by the underlying colour flow. In particular, we demonstrate that the emitted gluon exhibits a preference for the hard gluon direction, rather than being distributed uniformly among the three hard jets.

To illustrate this effect, we consider a representative helicity configuration $q^+\aq^- Z g^+ g^+ \to 0$, noting that the analysis can be straightforwardly extended to the remaining helicity configurations. The colour-summed squared amplitude for this process, up to an overall normalisation factor, can be expressed as,
\begin{align}
	\sum_{\text{colours}}	\left|	\amp{+-\Sigma++}{1_q\,2_{\aq}\,3_Z\,4_g\,5_{g}}\right|^2\,&\simeq\,(N^{2}-1)\bigg\{N\left(\left|\amp{+-\Sigma++}{1_q\,2_{\aq}\,3_Z\,4_g\,5_{g}}\right|^{2}+\left|\amp{+-\Sigma++}{1_q\,2_{\aq}\,3_Z\,5_g\,4_{g}}\right|^{2}\right) \nn
	&-\frac{1}{N}\left|\amp{+-\Sigma++}{1_q\,2_{\aq}\,3_Z\,4_g\,5_{g}}+\amp{+-\Sigma++}{1_q\,2_{\aq}\,3_Z\,5_g\,4_{g}}\right|^{2}\bigg\}\,,
	\label{eq:sqampgen}
\end{align}
while the Born-weighted angular contribution at LP takes the form,
\begin{align}
W_{q\aq g}=(N^{2}-1)\bigg\{N\left(W_{14}+W_{24}\right) - \frac{1}{N}W_{12} \bigg\}\,,
\label {eq:Wqaqg}
\end{align}
when the gluon $5_g$ becomes soft. 
As in the preceding discussion, the sum over the three physical polarisation states of the $Z$ boson is implicit and is denoted by $\Sigma$ and $N=3$ for the $SU(3)$ colour representation. It is evident from eq.~\eqref{eq:Wqaqg} that the radiation function $W_{12}$ associated with the $q\aq$ dipole enters with a negative, colour suppressed weight. Consequently, this contribution vanishes in the large-$N$ limit, explicitly exhibiting the role of colour coherence in suppressing radiation in the $q\aq$ inter-jet region.

To make this asymmetry quantitatively transparent, we consider the Mercedes configuration in which the three hard jets lie in a common plane, are equally separated in azimuth, and carry identical energies. This choice ensures that the three inter-jet regions are kinematically and geometrically equivalent, such that any observed asymmetry can be attributed entirely to the underlying colour structure. We choose the azimuthal orientations,
\begin{align}
\phi_q=0, \quad \phi_\aq=\frac{2\pi}{3}, \quad \phi_g=\frac{4\pi}{3},
\end{align}
and restrict the soft gluon emission to the same plane, with azimuthal angle $\phi$.

We subsequently determine the bi-sector directions associated with the three inter-jet regions and present the corresponding results in Table~\ref{tab:Wqaqg}. The resulting asymmetry in the bi-sector directions provides a clear indication of the depletion of radiation in the $q\aq$ region relative to the two other regions that are gluon-associated. This serves as a direct manifestation of the drag effect arising from the underlying colour correlations.

\begin{table}[h!]
    \centering
    \begin{tabular}{|c|c|c|c|} 
        \hline
        $\phi$ & Inter-jet Region & $W_{q\aq g}^{\rm LP}$ & $W_{q\aq g}^{\rm NLP}$ \\ 
        \hline
        $\frac{\pi}{3}$  & $q\aq$  & 28 & $\frac{14}{3}$ \\ 
        \hline
        $\pi$                & $\aq g$ & 88 & $\frac{176}{3}$ \\ 
        \hline
        $\frac{5\pi}{3}$ & $q g$   & 88 & $\frac{44}{3}$ \\ 
        \hline
    \end{tabular}
    \caption{(N)LP values of $W_{q\aq g}$ evaluated at the bisector directions of the three inter-jet regions.}
    \label{tab:Wqaqg}
\end{table}

We extend the same analysis to NLP, where the radiation functions are weighted by the corresponding Born-weighted NLP squared amplitude contributions. The resulting modifications to the bi-sector directions are also reported in the final column of Table~\ref{tab:Wqaqg}, from which it is evident that the NLP results exhibit the same qualitative pattern, providing further support for the persistence of the drag effect beyond the leading power approximation. 
Unlike $W_{q\aq g}^{\rm LP}$, the values of $W_{q\aq g}^{\rm NLP}$ evaluated along the bi-sectors of the $q g$ and $\aq g$ inter-jet regions are no longer identical, reflecting the loss of invariance under the transformation $\phi\to-\phi$ in these two regions. This asymmetry is expected, as the next-to-soft gluon emission is sensitive to the spin of the emitting partons.

For a meaningful comparison with experimental measurements, it is more appropriate to consider radiation accumulated over finite angular regions rather than evaluating the emission probability along isolated directions. We therefore compute the following ratio, which quantifies the average radiation accumulated in the two gluon-associated inter-jet regions relative to that in the $q\aq$ region,
\begin{align}
\mathcal{R}=\frac{1}{2} \left(\frac{\int\limits_{\frac{2\pi}{3}+\delta}^{\frac{4\pi}{3}-\delta} W_{q\aq g}\,d\phi+\int\limits_{\frac{4\pi}{3}+\delta}^{2\pi-\delta} W_{q\aq g}\,d\phi}{\int\limits_{\delta}^{\frac{2\pi}{3}-\delta} W_{q\aq g}\,d\phi}\right) \,.
\end{align}
Here, the parameter $\delta$ regulates the integration boundaries by excluding regions sufficiently close to the hard jet axes. Such regions are experimentally inaccessible and, at the perturbative level, are sensitive to collinear singularities. Moreover, sufficiently close to the jet axes, non-perturbative hadronisation effects become increasingly important. Excluding these regions therefore provides a more reliable definition of the observable within the perturbative framework. We analyse the $\delta$ dependence of $\mathcal{R}$ by varying the angular exclusion parameter. Our results show that the ratio remains larger than unity, with the NLP contribution yielding an even larger enhancement relative to the LP prediction. This indicates that the NLP corrections further accentuate the relative preference for radiation in the $qg$ and $\aq g$ inter-jet regions over the $q\aq$ region. Thus, the inclusion of NLP effects reinforces the characteristic angular asymmetry associated with the drag effect and provides further support for the persistence of the drag effect beyond leading power. 
\begin{figure}[t]
\begin{center}
\includegraphics[scale=0.5]{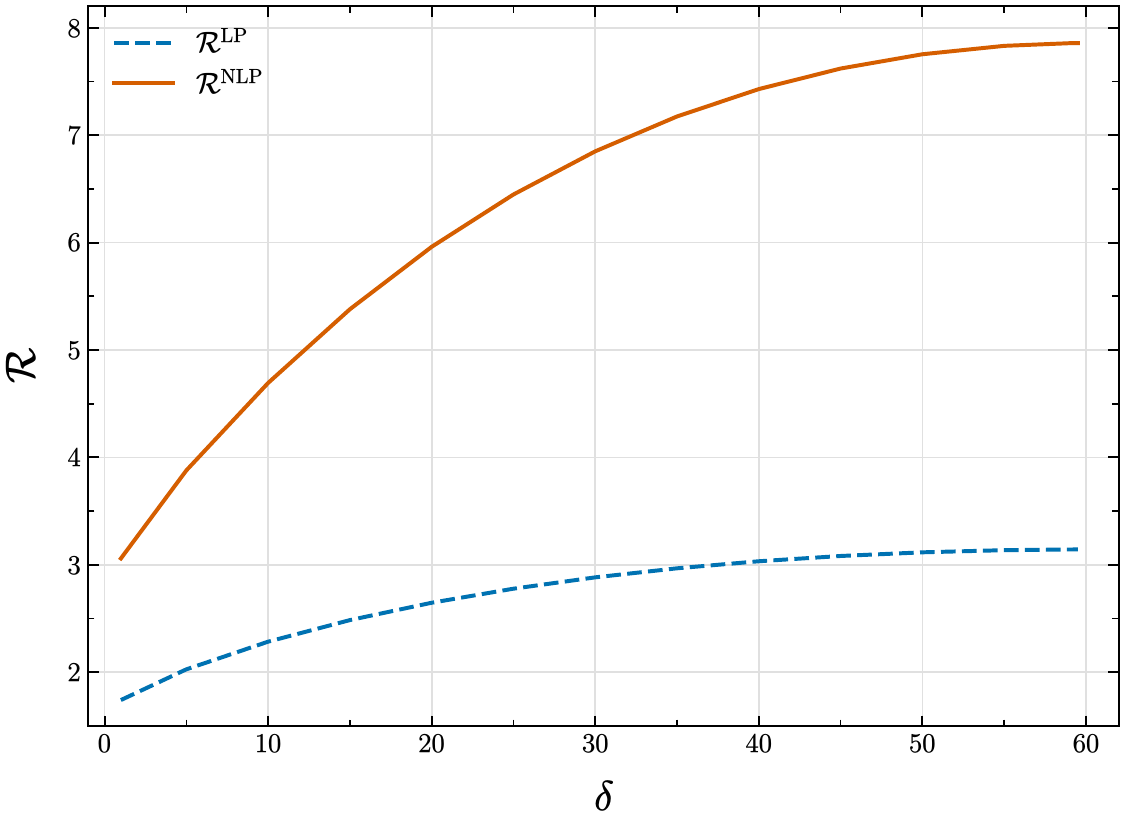}
\caption{
Dependence of $\mathcal{R}$ on the angular exclusion parameter $\delta$ (in degrees) at LP (blue dotted curve) and NLP (red solid curve) accuracy. Both distributions increase monotonically with $\delta$ and exhibit a gradual flattening as $\delta$ approaches $\frac{\pi}{3}$.}
\label{fig:drageffect}
\end{center}
\end{figure}
Figure~\ref{fig:drageffect} presents the angular dependence of $\mathcal{R}$ at LP and NLP accuracy, denoted by $\mathcal{R}^{\rm LP}$ and $\mathcal{R}^{\rm NLP}$, respectively, in the range $\frac{\pi}{180}<\delta<\frac{\pi}{3}$. Both results exhibit a monotonically increasing trend, with a pronounced rise at small values of $\delta$, followed by a gradual approach towards a plateau as $\delta$ increases towards $\frac{\pi}{3}$. A comparison of the two results reveals that the relative contribution of NLP corrections becomes more significant at larger angles. Specifically, the ratio $\mathcal{R}^{\rm NLP}/\mathcal{R}^{\rm LP}$ increases from approximately $1.7$ at small $\delta$ to about $2.5$ as $\delta$ approaches $\frac{\pi}{3}$. This behaviour highlights the increasingly significant role of NLP corrections in the vicinity of the bi-sectors and is consistent with the corresponding numerical results reported in Table~\ref{tab:Wqaqg}.

\section{NLP threshold logarithms}
\label{sec:zjet}
In this section, we present the results for NLP-LL corrections in the threshold limit for $Z$ boson production in association with a jet. This completes the study of jet associated massive colour-singlet production at NLP, building upon the earlier analyses of  \hjet\cite{Pal:2023vec,Pal:2025mgo} and \wjet\cite{Pal:2024eyr} production.

We compute the results for various diagonal and off-diagonal partonic production channels in \zjet
 production. We explicitly present the results for two representative channels and compare them with the corresponding results for \hjet and \wjet
 production to test the universality conjecture proposed in~\cite{Pal:2025ffp}. Our findings confirm the validity of the proposed universality across all the partonic channels involved. Consequently, the results for the remaining channels can be readily inferred from the known results for \hjet and \wjet production, by exploiting this universality.

\subsection{\zjet amplitudes}
The calculation of the NLP corrections to $Z$ boson production in association with a jet begins with the determination of the corresponding leading order scattering amplitudes. The general form of the amplitude involving a $Z$ boson, a $q\aq$ pair and $n$ gluons is given by,
\begin{align}
	\amp{\aq q}{Zn}(\{p_i,h_i,c_i\})\,=\,-i\,\fac\, g_s^{n}\sum_{\sigma\in S_{n}}(\tbf{c_{4}}\ldots\tbf{c_{n+3}})_{j_{1}j_2}{}\amp{h_1\,h_2\,h_3\,h_4\,\ldots\,h_{n+3}}{1_{\aq}\,2_{q}\,3_Z\,4_g\,\ldots\,(n+3)_g}\,,
	\label{eq:genqaqgZ}
\end{align}
where $S_{n}$ denotes the set of all $n!$ non-cyclic permutations of the gluons along the quark line. The $SU(3)$ colour generators are normalised as ${\rm Tr}(T^a T^b)=\frac{1}{2}\delta^{ab}$. The chiral couplings are defined as,
\begin{align}
 G_{\{L,R\}}\,=\,\sqrt{2}\, C_{\{L,R\}} \frac{e}{\sin{\theta_w}\cos{\theta_w}}\,, 
\end{align}
where $g_s$ is the strong coupling constant, $e$ is the electromagnetic
coupling, $\theta_w$ is the weak mixing angle, and 
$C_L=2\,(g_V+g_A)$ and $C_R=2\,(g_V-g_A)$ denote the left- and right-handed coupling coefficients, respectively. Here, the vector coupling $g_V=\frac{1}{2} (T_f^3-Q_f\sin^2{\theta_w})$ and the axial-vector coupling $g_A=\frac{1}{2} T_f^3$, with $T_f^3$ and $Q_f$ denoting respectively, the weak isospin and electric charge of the fermion $f\in\{q,\aq\}$. The overall coupling structure of the amplitude is determined by the helicities of the initial state quark and anti-quark. In the case of $W$ boson production, the right-handed coupling vanishes, $C_R=0$.

The squared amplitude for the process involving two gluons and a $Z$ boson can be expressed as,
\begin{align}
	\sum_{\text{colours}}	\left|	\amp{\aq q}{Z2}(\{p_i,h_i,c_i\})\right|^2\,&=\,\frac{1}{4}\fac^{2}\,g_{s}^{4}\,(N^{2}-1)\bigg\{N\left(\left|\amp{h_1\,h_2\,h_3\,h_4\,h_5}{1_{\aq}\,2_{q}\,3_Z\,\,4_g\,5_{g}}\right|^{2}+\left|\amp{h_1\,h_2\,h_3\,h_4\,h_5}{1_{\aq}\,2_{q}\,3_Z\,\,5_g\,4_{g}}\right|^{2}\right) \nn
	&-\frac{1}{N}\left|\amp{h_1\,h_2\,h_3\,h_4\,h_5}{1_{\aq}\,2_{q}\,3_Z\,\,4_g\,5_g}+\amp{h_1\,h_2\,h_3\,h_4\,h_5}{1_{\aq}\,2_{q}\,3_Z\,5_g\,4_g}\right|^{2}\bigg\}\,, 
	\label{eq:sqampgen}
\end{align}
with $N=3$ for $SU(3)$ colour representation. 

The evaluation of the NLP contributions requires the leading order amplitude as an input, upon which the appropriate shifts of the helicity spinors are subsequently performed. To construct the tree level amplitude, we adopt the same prescription of ref.~\cite{Pal:2025mgo}, in which the massive momentum of the $Z$ boson is expressed in terms of two auxiliary massless momenta, following the light-cone decomposition introduced in ref.~\cite{Kleiss:1985yh}. Explicitly the decomposition reads as,
\begin{align}
	p_3^\mu\,=\,p^\mu_{3_f}+\frac{\mzsq}{2\,p_3\cdot q} q^\mu\,,
	\label{eq:p3fq}
\end{align}
where $p^\mu_{3_f}$ and $q^\mu$ represent two light-like momenta. Using this parametrisation, the independent colour ordered amplitudes corresponding to the different helicity configurations, with the $Z$ boson polarisation kept explicit, can be expressed as,
\begin{align}
\amp{-+++}{1_q 2_\aq3_Z4_g}\,&=\, -m_Z^2\frac{\za{1}{q}^2}{\za{1}{4}\za{2}{4}\za{q}{3_f}^2}\,, \nn 
\amp{-+++}{1_q2_\aq3_Z4_g}\,&=\,\frac{\za{1}{3_f}^2}{\za{1}{4}\za{2}{4}} \,, \nn
\amp{-+0+}{1_q2_\aq3_Z4_g}\,&=\, m_Z \frac{\za{1}{q}\za{1}{3_f}}{\za{1}{4}\za{2}{4}\za{q}{3_f}}\,.
\end{align}
The remaining helicity amplitudes can be obtained from the CP properties of the scattering amplitudes. We have validated our results by computing the full squared amplitude for appropriately chosen different values of $C_L$ and $C_R$, recovering the corresponding results for \ajet and \wjet production.

The next step is to perform the phase space integration of the squared amplitudes over the unobserved partonic phase space. We employ the standard phase space parametrisation in $d=(4-2\epsilon)$ dimensions, as described below~\cite{Ravindran:2002dc,Beenakker:1988bq}, 
\begin{eqnarray}
	p_1&=&(E_1,0,\cdots,0,E_1) \,, \nonumber \\
	p_2&=& (E_2,0,\cdots,0,p_3\sin \psi, p_3\cos \psi - E_1) \,, \nonumber\\
	p_3&=&-(E_3,0,\cdots,0,p_3\sin \psi, p_3\cos \psi ) \,, \nonumber \\
	p_4&=&-\frac{\sqrt{s_{45}}}{2} (1,0,\cdots,0,\sin \theta_1 \sin \theta_2,\sin\theta_1\cos \theta_2,\cos \theta_1) \,, \nonumber\\
	p_5&=&-\frac{\sqrt{s_{45}}}{2} (1,0,\cdots,0,-\sin \theta_1\sin \theta_2,-\sin\theta_1\cos \theta_2,-\cos \theta_1)\,,
	\label{eq:para1}
\end{eqnarray}
which has been used extensively in the calculation of NLP threshold corrections for jet-associated processes~\cite{Pal:2023vec, Pal:2024eyr, Pal:2025ffp, Pal:2025mgo}. The helicity dependent differential cross section at NLP accuracy, after summing over the physical polarisation states of the $Z$ boson, can then be expressed as,
\begin{align}
	\left.s_{12}^2\frac{d^2\sigma^{h_1 h_2 h_4 h_5}}{ds_{13}ds_{23}}\right|_{\text{NLP}}
	\,&= \, \mathcal{F}_{ab}^{\{L,R\}} \left (\frac{s_{45}}{\mubar^2}\right )^{-\epsilon}\,\overline{\mathcal{A}_{\text{NLP}}^2} \,,
	\label{eq:crossx}
\end{align}
where $ \mathcal{F}_{ab}$ is given by,
\begin{align}
	\mathcal{F}^{\{L,R\}}_{ab}\,=\, \frac{1}{16} \kappa_{ab}\, (N^2-1)\,\fac^2\left( \frac{\alpha_{s}(\mubar^2)}{4\pi}\right )^2\,
	\left(\frac{s_{13}\,s_{23}-m_Z^2\,s_{45}}{\mubar^2\,s_{12}}\right )^{-\E} \,.
\end{align}
Here, $s_{45}$ denotes the threshold variable, and the scale $\mubar$ is defined as, $\mubar^2= 4\pi e^ {-\gamma_{E}\epsilon} \mu_r^2$. The factor $\kappa_{ab}$ accounts for the averaging over the colours of the initial-state partons, with $\kappa_{q\bar{q}}=1/N^{2}$ and $\kappa_{qg}=\kappa_{\bar{q}g}=1/(N(N^2-1))$. The angular integrated squared amplitude is defined as,
\begin{align}
	\overline{\mathcal{A}_\text{NLP}^2}\,=&\,\int_{0}^{\pi} d\theta_1\, (\sin\theta_1)^{1-2\E}\int_{0}^{\pi}d\theta_2\, (\sin\theta_2)^{-2\E} \AtsqNLP{} \,,
\end{align}
where $\AtsqNLP{}{}$ denotes the colour summed squared NLP amplitude for a given helicity configuration. For next-to-soft gluon emission, the NLP contribution to the colour ordered squared amplitude is defined by the interference between the NLP and LP amplitudes $\AsqNLP{}{} = 2 \,\text{Re} (\amp{}{\rm NLP}\amp{\dagger}{\rm LP})$, whereas, for soft quark or soft anti-quark emission, it is given by, $\AsqNLP{}{} = (\amp{}{\rm NLP}\amp{\dagger}{\rm NLP})$. 

The general form of the NLP scattering cross section is given by~\cite{Pal:2025ffp},
\begin{align}
	& \dsigma{h_1 h_2 h_4 h_5}{} \, = \, \left\{\mathcal{C}_{-1}\frac{1}{\epsilon}
	+\cll{}{} \slog
	\right\}
	(\amp{h_1h_2h_4}{})^2 \,.
	\label{eq:gensigmaNLP}
\end{align}
Following ref.~\cite{Pal:2025mgo}, we sum over the polarisation states of the $Z$ boson throughout and, consequently do not retain any polarisation information in the expression above.  
Here, $\cll{}{}$ denotes the coefficient of the leading logarithm at NLP in the threshold expansion. To investigate the universal feature discussed in ref.~\cite{Pal:2025ffp}, it is convenient to define a rescaled NLP-LL coefficient as $\displaystyle\cllbar=\,\frac{\cll{}{}}{\mathcal{F}_{ab}}$. In ref.~\cite{Pal:2025ffp}, we demonstrated that $\mathcal{C}_{-1}=-\cll{}{}$, and that the resulting single-pole is cancelled upon the consistent implementation of mass factorisation. Both the underlying identity and the cancellation have been explicitly 
verified for \wjet and \hjet production in refs.~\cite{Pal:2025mgo} and~\cite{Pal:2023vec,Pal:2024eyr}, respectively. In the present article, we extend this analysis to \zjet production, performing the calculation for all possible helicity configurations. 
In the following two subsections, we present the explicit NLP scattering cross sections for \zjet production in a representative diagonal and off-diagonal partonic channel, respectively. The corresponding results for the remaining channels can be readily inferred from those for \hjet and \wjet production, with the appropriate adjustments to the couplings and masses. 

\subsubsection{Diagonal channel}
We consider the representative diagonal channel in which an initial state $q\aq$ pair produces a $Z$ boson in association with two final state gluons. The corresponding momentum assignment is given below,
\begin{align}
q(p_1)+\aq(p_2) \rightarrow Z(p_3) + g(p_4) + g (p_5) \,.
\label{eq:qqzggdef}
\end{align}

We begin by considering the emission of a next-to-soft gluon, denoted by $(s)$, with `$+$' helicity. The relevant colour ordered squared amplitudes entering the colour-summed squared amplitude in eq.~\eqref{eq:sqampgen} are presented as follows, 
\begin{align}
\AsqNLP{-+++}{1_q2_\aq4_g5_{g(s)}}\,&=\, \frac{2 s_{14}}{\left(s_{12}+s_{24}\right) s_{45}}	\sqamp{-++}{1_q2_{\aq}4_g} \,, \nn
	\AsqNLP{-+++}{1_q2_{\aq}4_g5_{g(s)}}\,&=\, \frac{2 s_{14} s_{25}}{s_{15} \left(s_{12}+s_{24}\right) s_{45}}
	\sqamp{-++}{1_q2_{\aq}4_g} \,, \nn
	\left[\amp{-+++}{1_q2_{\aq}4_g5_{g(s)}} + \amp{-+++}{1_q2_\aq4_g 5_{g(s)}} \right]_{\text{NLP}}^2\,&=\, \frac{2 s_{12}}{\left(s_{12}+s_{14}\right) s_{25}}
\sqamp{-++}{1_q2_{\aq}4_g} \,.
	\label{eq:sgnlpplus}
\end{align}
Substituting these expressions into eq.~\eqref{eq:crossx}, we obtain the corresponding NLP-LL contribution to the differential cross section for this helicity configuration as given below,
\begin{align}
	\dsigma{-+++}{1_q\,2_\aq \,4_ g\,5_{g(s)}}
	\,=\, \mathcal{F}^{L}_{q\bar{q}}\,&\bigg \{  4 \pi \bigg(N-\frac{1}{N}\bigg) \bigg(\frac{   \sij{1}{2}}{(\sij{1}{2} +\sij{2}{3} ) \sij{1}{3}} \bigg) \slog \bigg\} \left|\amp{-++}{1_q\,2_{\aq}\,4_g}\right|^2.
	\label{eq:qaqggWp}
\end{align}

The analogous colour ordered squared amplitude expressions for the emission of a `$-$' helicity next-to-soft gluon are given by, 
\begin{align}
	\AsqNLP{-++-}{1_q2_\aq4_g5_{g(s)}}\,=& \,
\frac{1}{s_{14} \left(s_{12}+s_{14}\right)s_{25} s_{45}}
\bigg(s_{45} s_{12}^2-\left(s_{15} s_{24}+s_{14} \left(3
   s_{25}+s_{45}\right)\right) s_{12}\nn &+s_{14} \left(s_{15} s_{24}-s_{14}
   \left(3 s_{25}+2 s_{45}\right)\right) \bigg)
	\sqamp{-++}{1_q2_{\aq}4_g} \,, \nn
	\AsqNLP{-++-}{1_q2_\aq5_{g(s)4_g}}\,=& \,\frac{1}{\left(s_{12}+s_{14}\right) s_{15} s_{24} s_{45}}\bigg(
	s_{45} s_{12}^2+\left(s_{14} \left(s_{45}-s_{25}\right)-3 s_{15} s_{24}\right) s_{12}\nn&-2s_{15} s_{24}^2-s_{14}^2 s_{25}+s_{14} s_{24} \left(2
   \left(s_{25}+s_{45}\right)-s_{15}\right) \bigg) \sqamp{-++}{1_q2_\aq4_g} \,, \nn
	\left[\amp{-++-}{1_q2_{\aq}4_g5_{g(s)}}+\amp{-++-}{1_q2_\aq5_{g(s)4_g}}\right]_{\text{NLP}}^2\,=&\,\frac{1}{s_{14}
   \left(s_{12}+s_{14}\right) s_{15} s_{24} s_{25}}	
\bigg(-\left(\left(s_{14}+s_{24}\right) s_{45} s_{12}^2\right)\nn&+\left(\left(s_{25}-s_{45}\right)
   s_{14}^2+s_{24} \left(s_{15}+3 s_{25}+s_{45}\right) s_{14}+s_{15} s_{24}^2\right) s_{12}
\nn&+s_{14}\left(s_{14}+s_{24}\right) \left(s_{14} s_{25}-s_{15} s_{24}\right) \bigg)	\sqamp{-++}{1_q2_{\aq}4_g} \,.
	\label{eq:sgnlpminus}
\end{align}
Using these amplitudes, the corresponding NLP-LL contribution to the cross section is obtained as, 
\begin{align}
	\dsigma{-++-}{1_q2_{\aq} \,4_ g\,5_{g(s)}} &\,=\, \mathcal{F}^{L}_{q\bar{q}}\, \bigg \{4\pi \left(N-\frac{1}{N}\right)  \left(\frac{ \sij{2}{3}}{(\sij{1}{2}+\sij{2}{3}) \sij{1}{3}} - \frac{1}{\sij{2}{3}}\right) \slog \nn
	&-\frac{4\pi}{N}  \bigg[
	 \left( \frac{1}{\sij{2}{3}} + \frac{1}{\sij{1}{3}} - \frac{2}{\sij{1}{2}+\sij{2}{3}} \right)\alog \bigg]
	\bigg\}	\sqamp{-++}{1_q2_\aq4_g} \,.
	\label{eq:qaqggWm}
\end{align}

A comparison of the resulting expressions, given in eqs.~\eqref{eq:qaqggWp} and~\eqref{eq:qaqggWm}, with those for \wjet production reveals an identical functional structure, with the replacement $\mathcal{F}_{q\aq} \to \mathcal{F}^L_{q\aq}$. Moreover, the cross sections corresponding to the opposite helicity assignment of the incoming $q\aq$ pair, namely $1_q^+ 2_\aq^-$, follow directly from the expressions for the $1_q^- 2_\aq^+$ configuration through the replacement $\mathcal{F}^L_{q\aq} \to \mathcal{F}^R_{q\aq}$. This relation arises from the interchange of the left- and right-handed helicity configurations under the reversal of the incoming quark and anti-quark helicities. Such an interchange modifies the chiral coupling structure, mapping $\mathcal{F}^L_{q\aq}$ onto $\mathcal{F}^R_{q\aq}$, while leaving the rest of the cross section structure invariant.

The fact that these cross sections differ from their \wjet or \hjet counterparts only through the overall pre-factors and the corresponding Born amplitudes, once the contributions from both helicities of the next-to-soft gluon are summed,  implies that they inherit the same universality structure established in ref.~\cite{Pal:2025mgo}. The relevant addition of $\cllbar$ coefficients for \zjet production with right-handed couplings, corresponding to $\mathcal{F}^R_{q\aq}$, can be inferred directly from the results for \hjet production only, as the corresponding contribution in \wjet production vanishes, due to the fact that  
$W$ boson couples exclusively to left-handed fermions.

\begin{figure}[t]
	\centering
	\subfloat[][]{\includegraphics[scale=0.3]{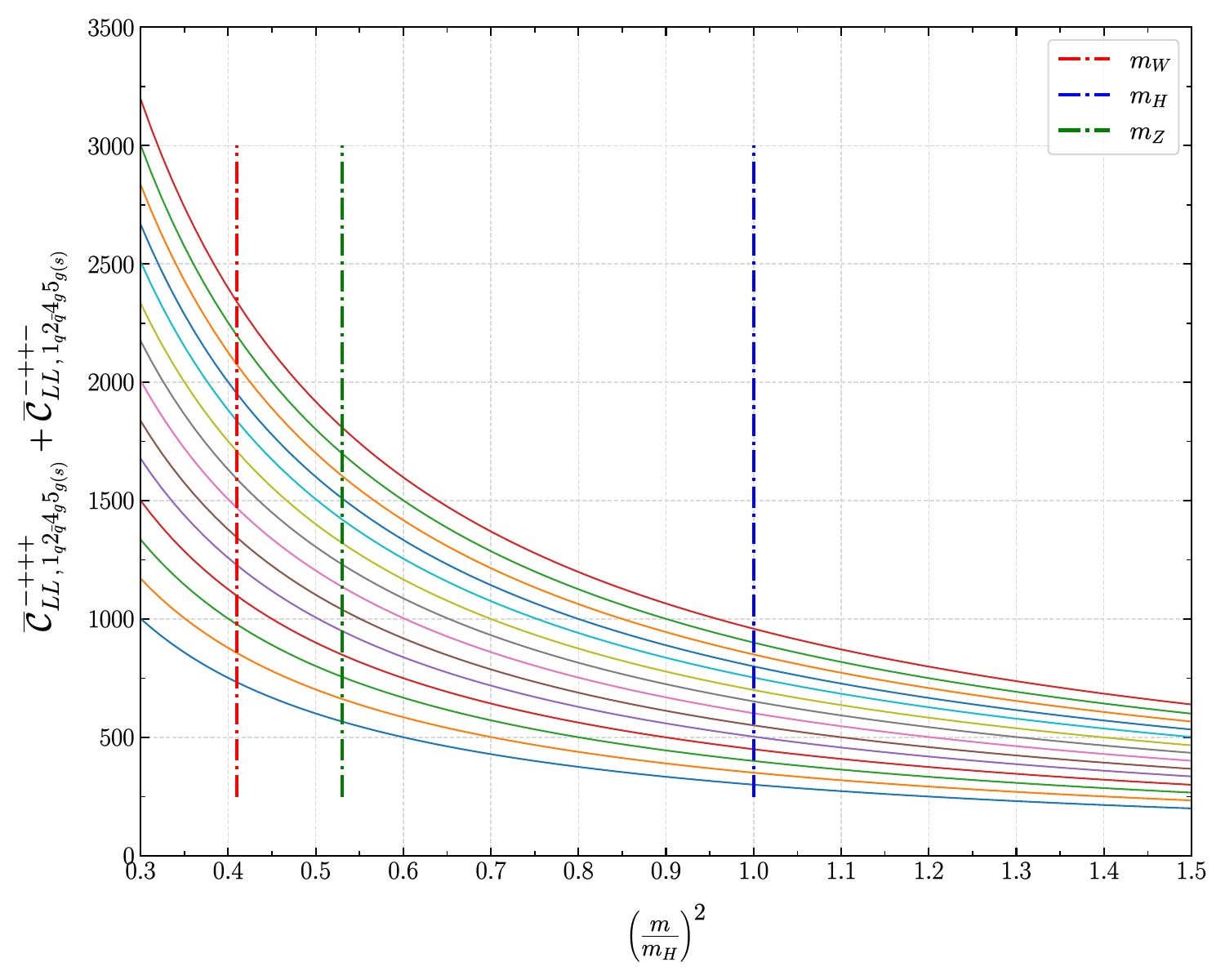} }
	\subfloat[][]{\includegraphics[scale=0.3]{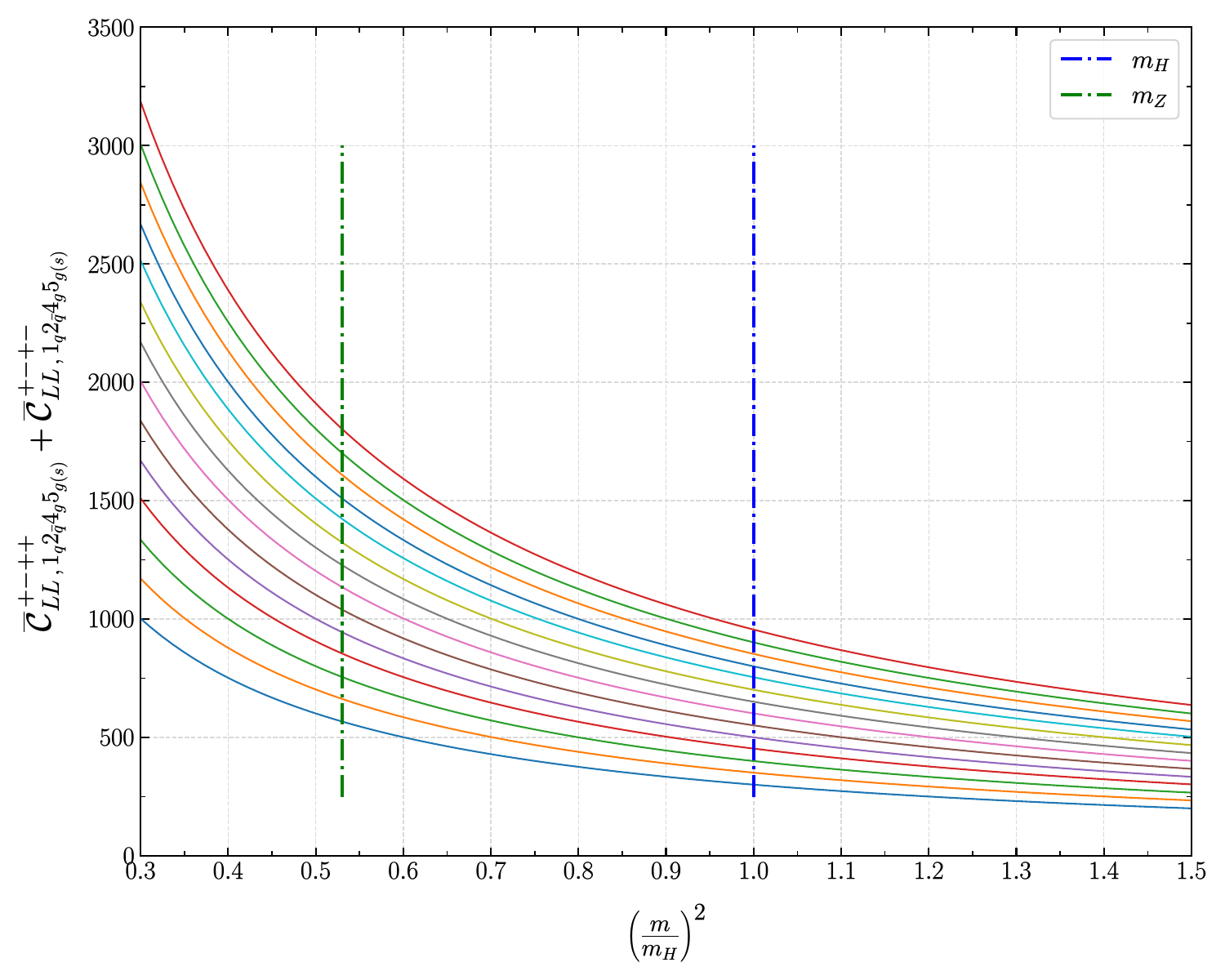} } \\
	\caption{$\cllbar$ in the diagonal channel for next-to-soft gluon radiation is evaluated for different colour-singlet masses at representative phase-space points for left- and right-handed currents associated with the gauge boson and fermions. Panels (a) and (b) correspond to left- and right-handed couplings, respectively. In both panels, the vertical green, red and blue lines indicate the corresponding values of $\cllbar$ for \zjet, \wjet and \hjet production, respectively.}	
\label{fig:qq-cll}
\end{figure}

In Figure~\ref{fig:qq-cll}, we present the summed coefficient $\cllbar$ for different helicity configurations and representative phase-space points, as a function of the mass ($m$) of the colourless massive final state particle, expressed in units of the Higgs boson mass ($m_H$). For left-handed couplings, the results in panel (a) exhibit a smooth correspondence under the replacement of the $Z$ boson mass by the $W$ boson and Higgs boson masses. For right-handed couplings, an analogous correspondence is observed between the 
$Z$ and Higgs boson masses in panel (b). These results provide an explicit demonstration of the universality relations established in ref.~\cite{Pal:2025mgo}.

\subsubsection{Off-diagonal channel}
We consider an off-diagonal partonic channel for illustrative purposes given by, 
\begin{align}
g(p_1) + q(p_2)+Z(p_3)+\aq(p_4)+g(p_5) \rightarrow 0\,.
\end{align}
In this channel, NLP-LL contributions arise from two distinct configurations: one in which the final state gluon becomes next-to-soft and another in which the final state quark becomes soft. For the configuration involving a next-to-soft gluon, the relevant squared matrix elements can be obtained from those in eq.~\eqref{eq:qaqggWp} through the following relabelling of momenta, 
\begin{align}
\left\{1\rightarrow2,2\rightarrow4,4\rightarrow1\right \}\,.
\end{align}

The corresponding NLP scattering cross sections, obtained after integrating over the phase space of the unobserved partons are given by, 
\begin{align}
	\dsigma{+-++}{1_g2_q\,4_{\bar{q}}5_{g(s)}}\,=\,  \mathcal{F}^{L}_{qg} \bigg\{ & 4 \pi N \bigg [\left (\frac{ s_{12}}{\left(s_{12}+s_{13}\right) s_{23}} \right) \slog  \bigg] \bigg \} 
	 \left|\amp{-++}{2_q4_{\bar{q}} 1_g}\right|^2 \,, \nn
	\dsigma{+-+-}{1_g2_q\,4_{\bar{q}}5_{g(s)}}\,=\,\mathcal{F}^{L}_{qg} \bigg \{ & 4\pi N \bigg [\left
	(\frac{4}{\sij{2}{3}}-\frac{1}{\sij{1}{3}} - \frac{2\sij{1}{2}}{\sij{2}{3}(\sij{1}{2}+\sij{1}{3})}\right) \slog  \nn
	& + \left( \frac{1}{\sij{2}{3}} - \frac{2}{\sij{1}{2}+\sij{1}{3}} \right) \alog \bigg] \nn
	& + \frac{4\pi}{N} \bigg [\left(\frac{1}{\sij{1}{3}} \right) \bigg] \slog\bigg \} \left|\amp{-++}{2_q4_{\bar{q}} 1_g}\right|^2 \,.
	\label{eq:qgsg}
\end{align}
As expected, these results coincide with those for \wjet production upon making the replacement $\mathcal{F}\rightarrow \mathcal{F}^{L}$. Furthermore, as discussed earlier, the results for the helicity configurations with flipped quark and anti-quark helicities can be obtained by replacing $\mathcal{F}^L$ with $\mathcal{F}^{R}$.

\begin{figure}[htb]
	\centering
	\subfloat[][]{\includegraphics[scale=0.3]{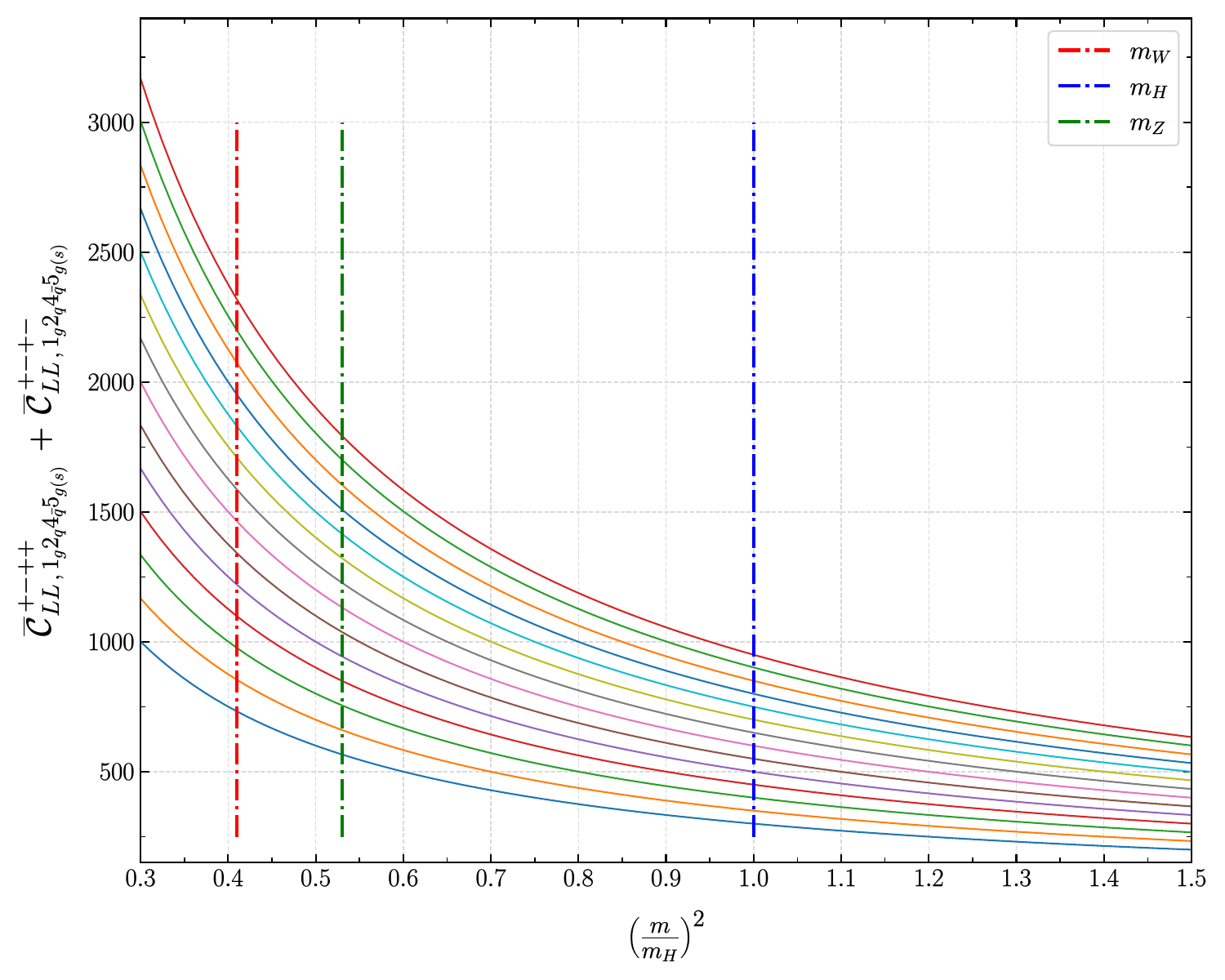} }
	\subfloat[][]{\includegraphics[scale=0.3]{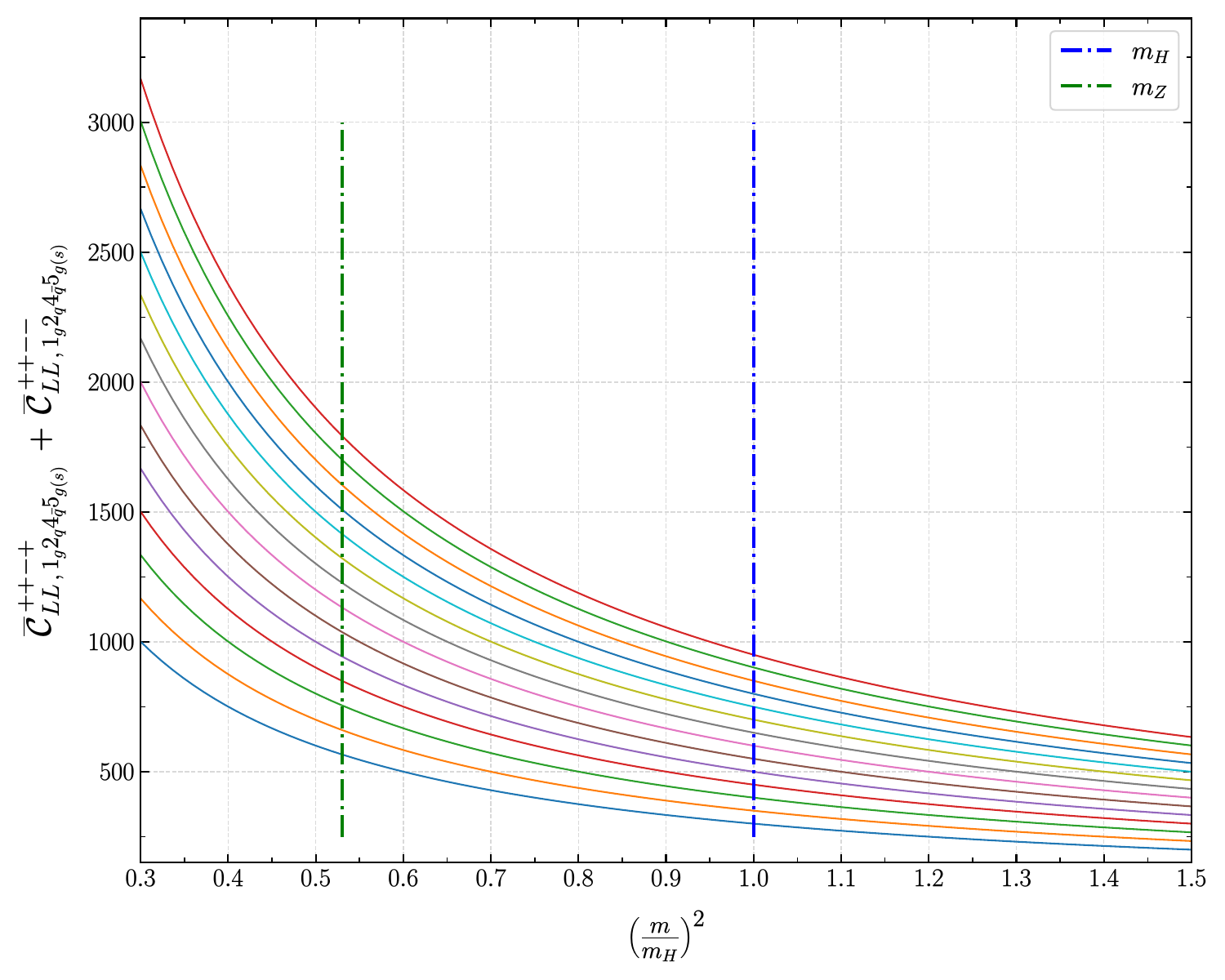} } 
	\caption{Variation of $\cllbar$ in the off-diagonal channel with the mass of the colour-singlet particle, evaluated at representative phase-space points, for next-to-soft gluon radiation associated with the gauge boson and fermionic currents. Panels \txb{(a)} and \txb{(b)} display the results for left- and right-handed currents, respectively. The vertical green, red and blue lines denote the corresponding values of $\cllbar$ for \zjet, \wjet and \hjet production, respectively.} 
\label{fig:qgcllsg}
\end{figure}

The squared amplitudes and the corresponding NLP scattering cross sections for \zjet production, in the soft quark limit, are presented for two different helicity configurations as follows, 
\begin{align}
\AsqNLP{+-++}{5_g2_q4_{\aq(s})1_g}\,&=\,\frac{1}{\sij{1}{4}} \, \sqamp{+-+}{1_{\aq}2_q5_g} \,, \nn
\AsqNLP{+-++}{1_g2_q 4_{\aq(s)5_g}}\,
\,&=\, \frac{\sij{1}{2}}{\sij{2}{5} \sij{1}{4}} \sqamp{+-+}{1_{\aq}2_q5_g} \,, \nn
\left[\amp{+-++}{1_g2_q4_{\aq(s})5_g}+ \amp{+-++}{5_g2_q 4_{\aq(s)1_g}}\right]^2_{\text{NLP}}\,&=\,\frac{\sij{1}{5}\sij{2}{4}}{\sij{2}{5}\sij{4}{5}\sij{1}{4}} \sqamp{+-+}{1_{\aq}2_q5_g}\,,
\end{align}
\begin{align}
\dsigma{+-++}{1_g2_q\,4_{\aq(s)}5_g}\, &=\,\mathcal{F}^{L}_{qg} \bigg \{ 4 \pi \bigg(N-\frac{1}{N}\bigg) \bigg [\left (\frac{1}{2\sij{2}{3}}\right) \slog  \bigg]
        \bigg \} \left|\amp{+-+}{1_{\aq} 2_ q5_g}\right|^2 \,, \nn
\end{align}

\begin{align}
\AsqNLP{+-+-}{1_g2_q 4_{\aq(s)5_g}}\,&=\,0\,,\nn
\AsqNLP{--++}{5_g2_q4_{\aq(s)}1_g}\,&=\,
\frac{1}{\sij{1}{4}} \sqamp{-+-}{2_q1_\aq5_g} \,,\nn
\left[ \amp{+-+-}{1_g2_q 4_{\aq(s)5_g}} 
+
\amp{--++}{5_g2_q4_{\aq(s)}1_g}
\right]^2_{\text{NLP}}\,&=\,
\frac{1}{\sij{1}{4}} \sqamp{-+-}{2_q1_\aq5_g} \,,\nn
\end{align}
\begin{align}
\dsigma{+-+-}{1_g2_q 4_{\aq(s)5_g}}\,&=\,\mathcal{F}^{L}_{qg} \bigg \{ 4 \pi \bigg(N-\frac{1}{N}\bigg) \bigg [\left (\frac{1}{2\sij{2}{3}}\right) \slog  \bigg]
        \bigg \} \left|\amp{-+-}{2_q 1_{\aq}5_g}\right|^2 \,,
\end{align}
yielding identical rescaled NLP-LL coefficients $\cllbar$ in both cases.

\begin{figure}[htb]
	\centering
	\subfloat[][]{\includegraphics[scale=0.3]{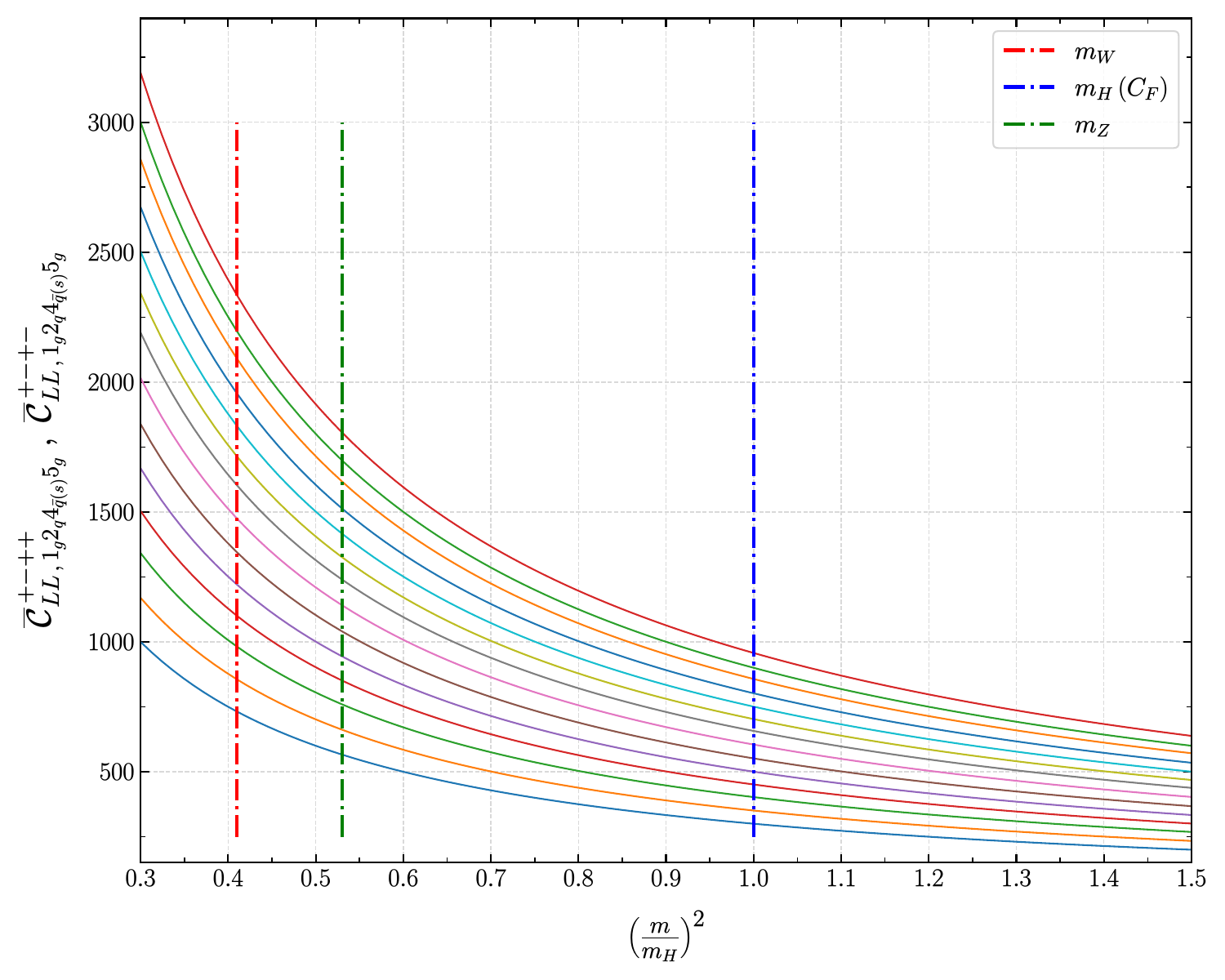} }
	\subfloat[][]{\includegraphics[scale=0.3]{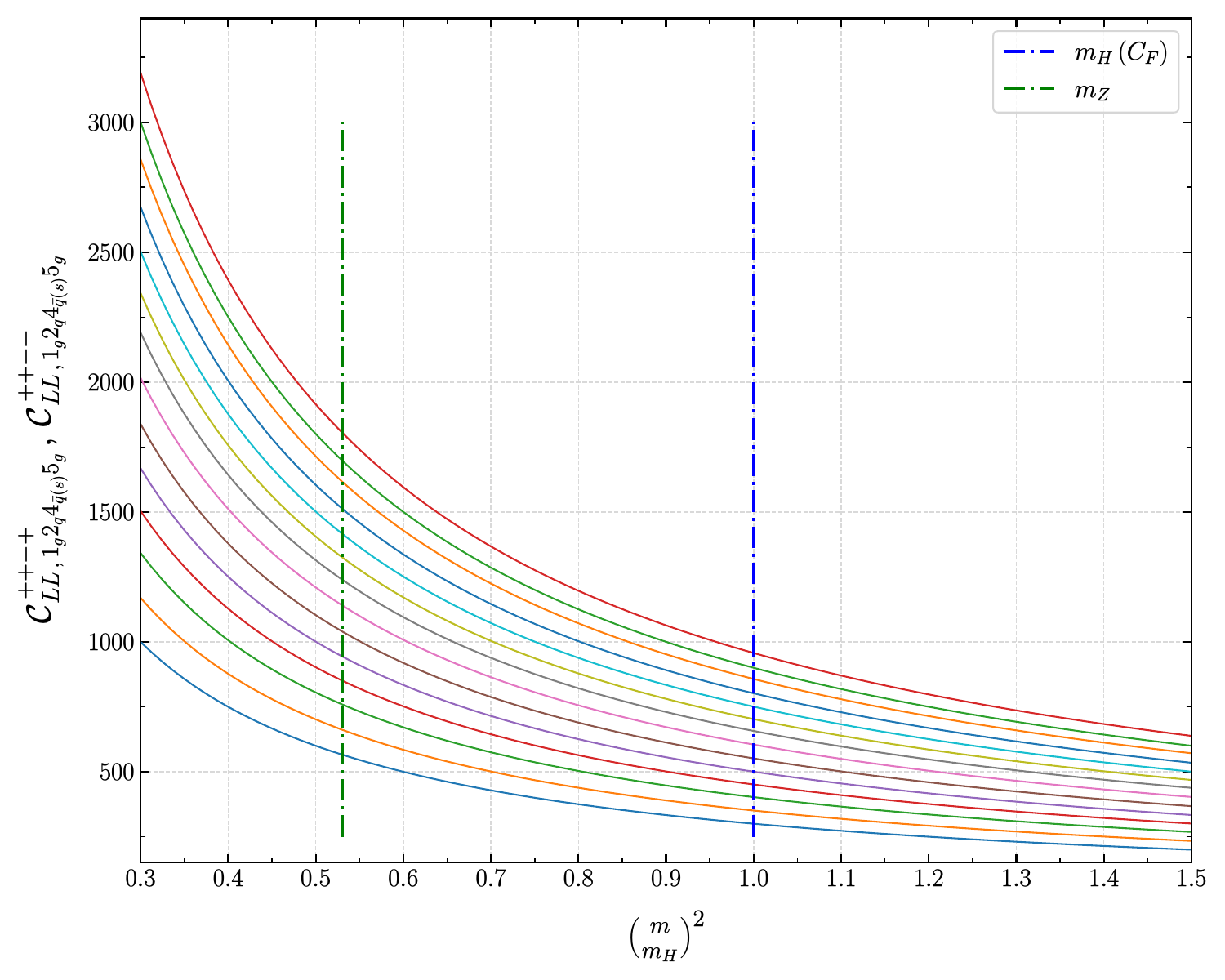} } 
	\caption{Values of $\cllbar$ in the off-diagonal channel for soft quark radiation associated with the gauge boson and fermionic currents as a function of the colour-singlet mass, evaluated at representative phase-space points. Panels \txb{(a)} and \txb{(b)} correspond to the left- and right-handed cases, respectively. The vertical green, red and blue lines indicate the corresponding values for \zjet, \wjet and \hjet production, respectively. The notation  $m_H(C_F)$ signifies that the universal behaviour in 
\hjet production is confined to the contribution proportional to $C_F$, as discussed in ref.~\cite{Pal:2025ffp}.}
\label{fig:qgcllsq}
\end{figure}

Figures~\ref{fig:qgcllsg} and~\ref{fig:qgcllsq} illustrate the dependence of $\cllbar$ on the colour-singlet mass $m$, expressed in units of the Higgs boson mass $m_H$, for different helicity configurations. The two figures correspond to next-to-soft gluon and soft quark radiation, respectively, at representative phase-space points. In both figures, panels (a) demonstrate a smooth correspondence among the results for \zjet, \wjet and \hjet production for left-handed couplings as the mass of the colour-singlet particle varies. Similarly, panels (b) exhibit an analogous correspondence between \zjet and \hjet production for right-handed couplings. The \wjet contribution is absent in this case, owing to the purely left-chiral nature of the $W$ boson coupling.

It is straightforward to verify that changing the chirality of the current from left-handed to right-handed amounts to replacing the overall pre-factor $\mathcal{F}^L$ with $\mathcal{F}^R$, while leaving the remaining structure of the NLP corrections unchanged. Moreover, the resulting corrections agree with those obtained for \wjet production in~\cite{Pal:2025mgo}. We also observe that the contributions proportional to $C_F=\frac{N^2-1}{2N}$ exhibit the same universal structure as established in ref.~\cite{Pal:2025ffp}.

The NLP corrections for the remaining partonic channels, which are explicitly calculated but not reported here, can be obtained straightforwardly by exploiting the universality relations established in ref.~\cite{Pal:2025mgo}. Depending on whether a given channel is allowed in \wjet production, the corresponding results can be inferred either only from the \hjet results, or from both the \hjet and \wjet results. The latter is applicable to channels that are present in \wjet production owing to the purely left-handed coupling of the charged weak current to fermions. 

To summarise, our explicit calculation of the NLP corrections to \zjet production demonstrates that \hjet production captures the most general structure of such corrections. In particular, the NLP corrections for the production of an arbitrary colour-singlet state in association with a jet, for any partonic helicity configuration, can be obtained by replacing the phase-space dependent factor $\mathcal{F}_{ab}$ with the corresponding factor for the process under consideration. This replacement effectively amounts to substituting the Higgs boson mass with the mass of the relevant colour-singlet state, while leaving the remaining structure of the NLP corrections unaltered.

\section{Conclusion}
\label{sec:conclu}
The study of NLP corrections has witnessed significant progress over the past decade, with several complementary approaches being developed to understand their structure and phenomenological implications. In this article, we have investigated the radiation function, a central ingredient in characterising the radiation pattern of gauge bosons and an important building block for the formulation of parton showers. A principal outcome of this study is the introduction of an angular ordered eikonal factor at the amplitude level. This construction provides a systematic framework for deriving the corresponding modified radiation functions at the squared amplitude level, thereby enabling the isolation of radiation associated with individual hard emitters in a dipole and substantially simplifying the calculation of the radiation pattern.

For colour-singlet production processes, we have demonstrated that the angular ordering property of soft gluon radiation, which holds at LP, is generally violated upon including the complete set of next-to-soft contributions at NLP. Interestingly, this violation is not uniform across helicity configurations -- a particular helicity component of the next-to-soft gluon emission retains the angular ordering structure. This observation provides a more differential understanding of the interplay between angular ordering and power suppressed soft radiation. We have further extended the radiation function formalism to soft (anti-)quark emission, which constitutes an essential ingredient in the NLP description. We find that soft quark radiation, much like next-to-soft gluon radiation, also violates angular ordering, demonstrating that this feature is a generic characteristic of NLP soft emissions.

We have subsequently examined the drag effect at NLP, which provides a characteristic manifestation of QCD soft radiation and colour coherence. In particular, our analysis of Mercedes configurations reveals that the angular asymmetry induced by QCD colour coherence, already present at LP, is further enhanced by the inclusion of NLP corrections. An interesting departure from the LP radiation pattern is also observed in the two predominantly populated inter-jet regions containing the gluon in $q\aq g$ configurations, where the azimuthal inversion symmetry is broken. These findings highlight the non-trivial modifications induced by power suppressed contributions to the angular structure of QCD radiation and demonstrate that the effects of colour coherence persist, and are even more pronounced, beyond the eikonal approximation.

Finally, we have addressed the remaining missing ingredient in the NLP corrections to jet-associated vector boson production by computing the NLP threshold corrections to 
\zjet production. This has enabled us to investigate the universality properties of the NLP-LL coefficients arising from next-to-soft gluon and soft-quark emissions in the production of massive colourless vector bosons in association with a jet. The results establish the universality conjecture proposed in ref.~\cite{Pal:2025mgo}, providing a further confirmation of the universal structure of the leading logarithmic NLP corrections across these processes.
 
Taken together, our results provide a systematic understanding of the radiation pattern beyond the leading power approximation, elucidating the role of angular ordering, helicity dependence and QCD colour coherence in the presence of NLP effects. Furthermore, the universality of the NLP-LL coefficients, whose validity we have explicitly tested and established for jet-associated massive colourless vector boson production, completes an important step towards validating the universality conjecture put forward in ref.~\cite{Pal:2025mgo}. This constitutes a significant development towards the construction of a systematic framework for NLP resummation. The radiation function formalism developed in this work, together with the established universality properties of the NLP threshold corrections at the leading logarithmic accuracy, provides a useful foundation for extending resummation techniques beyond the leading power approximation and incorporating power suppressed effects into higher accuracy parton shower formalisms.

\section*{Acknowledgements}
We thank V. Ravindran for carefully reading the manuscript and providing valuable comments. 
The research of SP is supported by the Alexander von Humboldt Foundation. The work of
SR is supported by the Department of Space, Government of India. SS acknowledges PRL, Ahmedabad for the support provided during the initial phase of this work. SS also acknowledges the hospitality of the CERN Theoretical Physics Department, where part of this work was carried out. SS thanks J.M. Campbell and M.H. Seymour for useful discussions.

\bibliographystyle{bibstyle}
\bibliography{nlpref}
\end{document}